# Finding self-consistent solutions by physics-informed neural network

BANDO Takahiro[*1], OTOMURA Kotaro[*1], YOSHIMURA Genta[*1], MATSUYAMA Akinobu[*2], and HONDA Mitsuru[*2]

[*1]Mitsubishi Electric    [*2]Kyoto University

A physics-informed neural network (PINN) can be used as a differential equation solver by using only the residuals of the differential equations, boundary conditions, and initial conditions. Owing to advantages such as being mesh-free and enabling fast inference once trained, PINNs have been increasingly studied for various applications. However, methods for solving self-consistent equations have not yet been sufficiently discussed. In this paper, we investigate how to obtain self-consistent solutions with PINNs. As a concrete example, we consider the axisymmetric Grad-Shafranov equation, which describes the equilibrium of magnetically confined fusion plasmas. We found that pre-training of the network weights enables self-consistent solutions to be obtained stably. The obtained solutions agree closely with those computed by a finite element method solver.

## 1. Introduction

A physics-informed neural network (PINN) [1] is a neural network whose loss terms include residuals based on differential equations, boundary conditions, and initial conditions. PINNs offer several advantages, including mesh-free formulation and fast inference once trained. Since their introduction in 2019 [1], their use has spread rapidly across many fields of science and engineering. PINNs are generally used not only as forward problem solvers for differential equations but also as inverse problem solvers. In the latter case, the loss function additionally includes residuals between the network output and measured values related to the solution. To use a PINN as an inverse problem solver for a given differential equation, a method for solving it as a forward problem must first be established. Along with applications in various fields, the training methods of PINNs themselves have been improved [2,3], and benchmarks have been conducted [4].

One field of application of PINNs is magnetic confinement fusion. A representative differential equation in this field is the axisymmetric Grad-Shafranov (GS) equation [5], which is a nonlinear elliptic partial differential equation (Eq. 1).

$$\mathcal{F}(\psi(r,z)) \equiv$$

$$\frac{\partial^2\psi}{\partial r^2} - \frac{1}{r}\frac{\partial\psi}{\partial r} + \frac{\partial^2\psi}{\partial z^2} + \mu_0 r^2 \frac{dp(\psi)}{d\psi} + \frac{1}{2}\frac{dF^2(\psi)}{d\psi} = 0. \quad \text{(Eq. 1)}$$

Here, $(r,z)$ are the spatial coordinates, $\psi$ is the poloidal magnetic flux, $\mu_0$ is the vacuum permeability, and the pressure profile $p$ and the poloidal current profile $F$ are free functions. In the GS equation, $p(\psi)$ and $F(\psi)$ are given, and the $\psi$ distribution is obtained. Methods for solving the GS equation with a PINN as a forward problem solver have also been studied; however, a previous study [6] demonstrated the PINN solution only for a simplified system of equations with the so-called Solov’ev profiles:

$$\frac{dp(\psi)}{d\psi} = A, \frac{dF^2(\psi)}{d\psi} = B. \quad \text{(Eq. 2)}$$

Here, $A$ and $B$ are real constants.

However, in actual experimental analyses, $p(\psi)$ and $F(\psi)$ are given as functions of the normalized poloidal flux $\hat{\psi}$, where $\hat{\psi}$ is defined as

$$\hat{\psi} = \frac{\psi - \psi_0}{\psi_e - \psi_0}. \quad \text{(Eq. 3)}$$

$\psi_e$ is $\psi$ on the boundary, and $\psi_0$ is the value of $\psi$ at the point where $|\nabla\psi| = 0$. This point, denoted by $(r_0, z_0)$, is called the magnetic axis. Substituting $p(\hat{\psi})$ and $F(\hat{\psi})$ into Eq. 1 yields

$$\frac{\partial^2\psi}{\partial r^2} - \frac{1}{r}\frac{\partial\psi}{\partial r} + \frac{\partial^2\psi}{\partial z^2} + \mu_0 r^2 \frac{dp(\psi,\psi_0)}{d\psi} + \frac{1}{2}\frac{dF^2(\psi,\psi_0)}{d\psi} = 0. \quad \text{(Eq. 4)}$$

Equation 4 shows that the prescribed profiles $p(\psi,\psi_0)$ and $F(\psi,\psi_0)$ depend on the unknown $\psi$ through $\psi_0$. Therefore, $\psi$, $p$, and $F$ must be determined self-consistently.

In this study, we use a PINN as a forward problem solver to obtain the self-consistent solution of the GS equation (Eq. 4), and report the results.

## 2. Method for obtaining self-consistent solutions of the GS equation

First, we describe the calculation conditions. The boundary shape was given by

$$r_{LCFS} = R_0\{1 + \varepsilon\cos(\tau + \alpha\sin\tau)\} \quad \text{(Eq. 5)}$$

$$z_{LCFS} = R_0\varepsilon\kappa\sin(\tau). \quad \text{(Eq. 6)}$$

Here, $\tau$ is a parameter in $[0, 2\pi]$. The other parameters were taken from those of JT-60SA [7], a representative magnetic confinement plasma experimental device. Equations 5 and 6 define an elongated shape, which in this study is shown by the black solid line in Fig. 3. The magnetic axis $(r_0, z_0)$ defined above is expected to be a unique point within the boundary. Next, the profiles were given as $p(\hat{\psi}) \propto (1 - \hat{\psi})^2$ and $F(\hat{\psi}) - C \propto 1 - \hat{\psi}$, where $C$ is a real constant. The loss function was given by $\mathcal{L} = \mathcal{L}_{PDE} + \mathcal{L}_{BC}$, where $\mathcal{L}_{PDE}$ is the mean squared error of $\mathcal{F}(\psi(r, z))$ at the collocation points, and $\mathcal{L}_{BC}$ is the mean squared error of $\psi - \psi_e$ on the boundary. $\psi_e$ was set to be zero. The collocation points were generated using the Halton sequence [8]. A fully connected neural network was used, with input $(r, z)$, output $\psi$, three hidden layers, and 30 nodes in each hidden layer. The tanh function was used as the activation function. The total number of epochs was 2000.

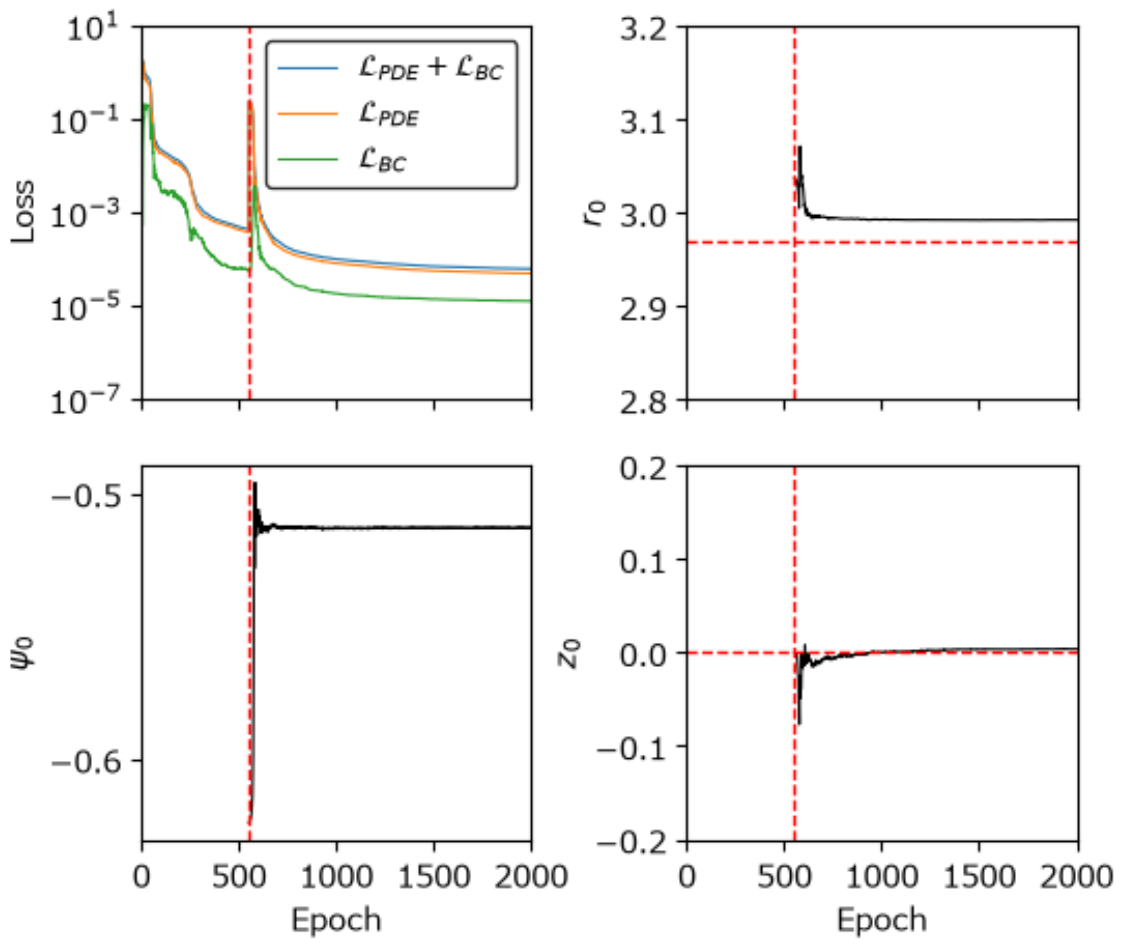

Fig. 1. (Top left) Loss terms, (bottom left) estimated $\psi_0$, (top right) estimated $r_0$, and (bottom right) estimated $z_0$ versus epoch. The red vertical line indicates the end of the warm-up (epoch 550). The horizontal red lines indicate the initial search positions.

Next, we describe the training method. To obtain the self-consistent solution, we searched for the point satisfying $|\nabla\psi| = 0$ at each epoch, starting from an initial point and using gradients computed by automatic differentiation. With this approach, $\psi_0$ and the magnetic axis $(r_0, z_0)$ are expected to converge to certain values as the epochs proceed. Here, the magnetic axis $(r_0, z_0)$ is expected to be a unique point satisfying $|\nabla\psi| = 0$. However, immediately after the network is initialized, there are generally multiple points satisfying $|\nabla\psi| = 0$. Therefore, as a warm-up, we pre-trained the network for the first 550 epochs using the Solov'ev profiles (Eq. 2) so that the point satisfying $|\nabla\psi| = 0$ becomes unique.

## 3. Results of self-consistent solutions of the GS equation and comparison with a finite element method solver

We now describe the results obtained by the PINN. In Fig. 1, the warm-up is performed until the red vertical line (550 epochs). After the warm-up, the loss $\mathcal{L}$, the estimated $\psi_0$, the estimated $r_0$, and the estimated $z_0$ are seen to converge to constant values.

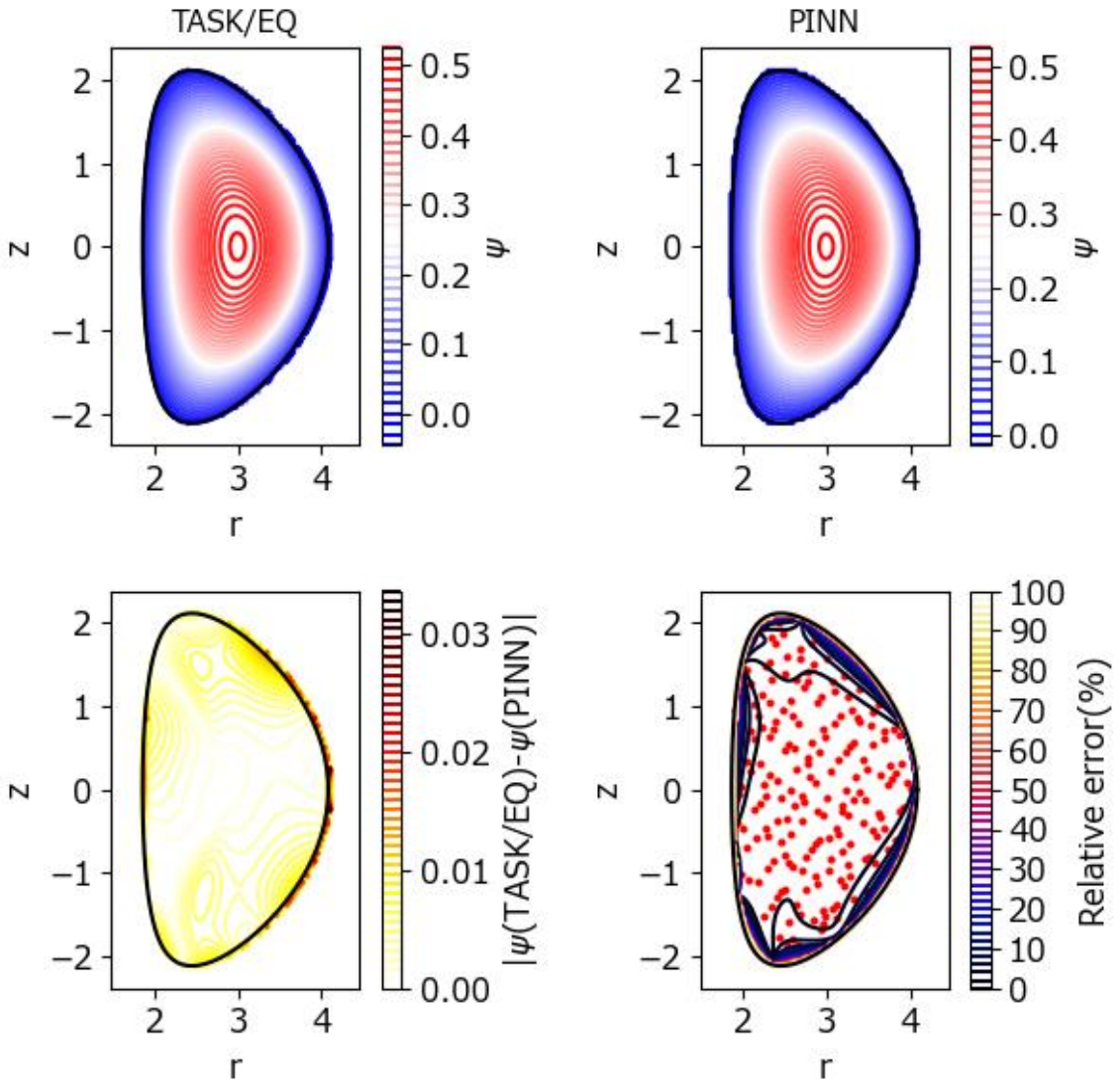

Fig. 2. (Top left) $\psi$ distribution obtained by TASK/EQ; (top right) $\psi$ distribution obtained by the PINN; (bottom left) absolute error; (bottom right) relative error (%). Red dots indicate collocation points.

Next, we evaluated the trained model at points other than the collocation points. Figure 2 compares the result with that of TASK/EQ [9], a finite element method solver for the GS equation, computed under the same boundary condition, the same $p(\hat{\psi})$ profile, and the same $F(\hat{\psi})$ profile. The $\psi$ distributions obtained by the PINN and TASK/EQ agree well, with a relative error of less than 1% near the magnetic axis $(r_0, z_0)$. Figure 3 shows $|\mathcal{F}(\psi(r, z))|^2$, which is about $10^{-3}$ over a wide region inside the boundary, i.e., low even at points other than the collocation points. These results show that the proposed method enables a PINN to obtain the self-consistent solution of the GS equation.

## 4. Reduction of the final loss and the inferred $|\mathcal{F}(\psi(r, z))|^2$ by applying advanced training methods

To further improve the solution, we applied advanced PINN training methods [2,3], hereafter referred to as RBA-PINN [2] and GP-PINN [3], respectively. RBA-PINN assigns a weight to each collocation point and updates it at every epoch according to the residual at that point. This is expected to efficiently reduce the residuals at collocation points where they are large. GP-PINN first maps the inputs into two feature vectors using two parallel fully connected layers. Each hidden layer is then updated by element-wise multiplication with these feature vectors, combined with residual connections. This architecture is expected to mitigate the vanishing gradient problem. Because RBA-PINN modifies the weights of the collocation points and GP-PINN modifies the network architecture, the two methods can be used together.

Figure 4 compares these methods with the vanilla PINN. We define the "final loss" as the loss at epoch 2000. Compared with the vanilla PINN, RBA-PINN and GP-PINN each reduced the final loss to about 1/5, and their combination (RBA-PINN+GP-PINN) reduced it to about 1/60. The mean of the inferred $|\mathcal{F}(\psi(r,z))|^2$ distribution was also smaller for all three methods, with the combination reducing it to about 1/20.

In addition, RBA-PINN and GP-PINN reduced both the absolute and relative errors of the inferred $\psi(r,z)$ distribution by about 5%.

## 5. Conclusion and future work

In this study, we showed that a PINN can obtain the self-consistent solution of the axisymmetric GS equation. Stable convergence was achieved by pre-training the network on an equation that does not require self-consistency (Eq. 2) before solving the self-consistent problem. The PINN solution agreed closely with the self-consistent solution obtained by the finite element method solver TASK/EQ. Furthermore, the advanced training methods RBA-PINN and GP-PINN reduced both the final loss and the mean of the inferred $|\mathcal{F}(\psi(r,z))|^2$ by more than one order of magnitude.

In future work, we will apply this forward-problem solution method to inverse problems.

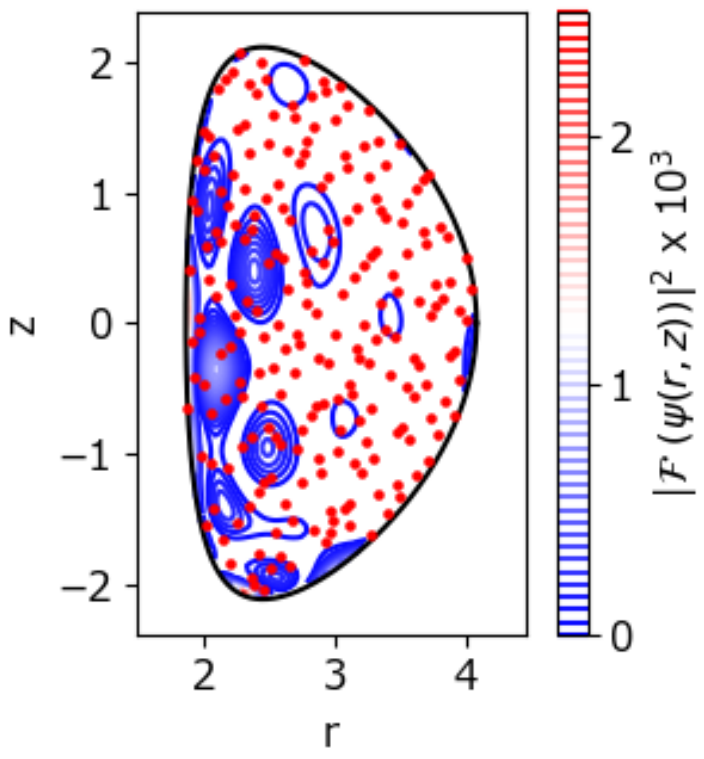

Fig. 3. Inferred $|\mathcal{F}(\psi(r,z))|^2$ distribution. Red dots indicate collocation points.

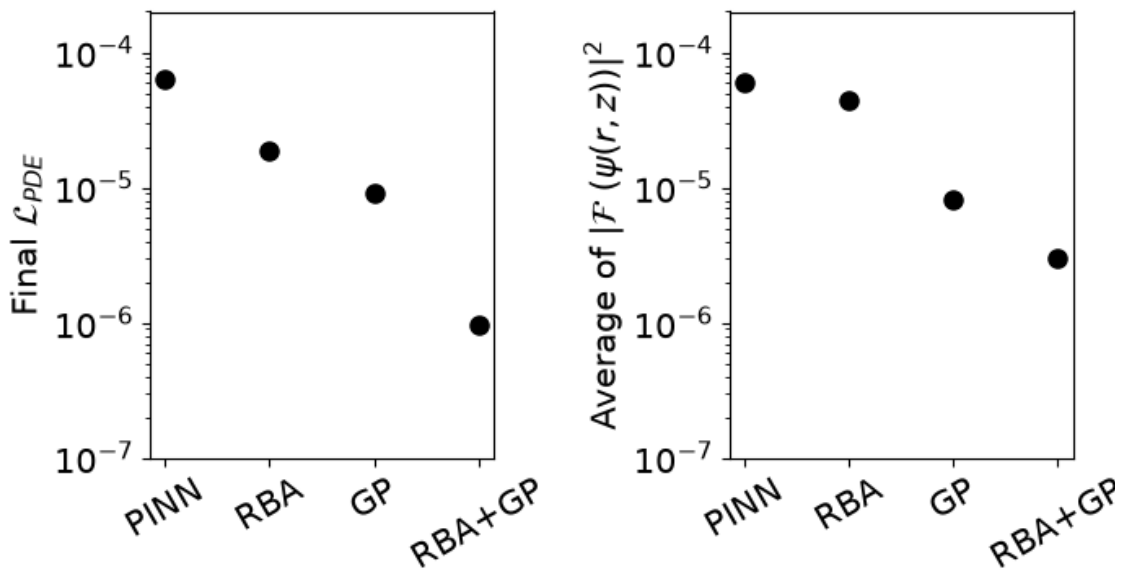

Fig. 4. (Left) Final loss and (right) mean of the inferred $|\mathcal{F}(\psi(r,z))|^2$ distribution for vanilla PINN, RBA-PINN, GP-PINN, and RBA-PINN+GP-PINN.